\def\preprintbuild{}
\documentclass[lettersize,journal]{IEEEtran}
\ifdefined\preprintbuild
	\usepackage{pdfpages}
\fi

\usepackage{amsmath}
\usepackage{amssymb}
\usepackage{array}
\usepackage{booktabs}
\usepackage[nocompress]{cite}
\usepackage{graphicx}
	\graphicspath{{figures/}{bio/}}
\usepackage{xcolor}
\usepackage{siunitx}
\usepackage{listings}
	\makeatletter
	\lst@AddToHook{OnEmptyLine}{\vspace{-0.5\baselineskip}}
	\makeatother

\usepackage[hidelinks]{hyperref}

\begin{document}
\bstctlcite{IEEEexample:BSTcontrol}

\title{Managing Per-Thread State in C++ Across Threading APIs and Implementations:\texorpdfstring{\\}{} An Experimental Study and Guidelines}

\author{Daniel Langr%
\ifdefined\preprintbuild
	\thanks{This work has been submitted to the IEEE for possible publication. Copyright may be transferred without notice, after which this version may no longer be accessible.}%
\else
	\thanks{Manuscript received Month DD, YYYY; revised Month DD, YYYY.}%
\fi%
\thanks{D. Langr is with the Department of Computer Systems, Faculty of Information Technology, Czech Technical University in Prague, Th\'{a}kurova 9, 160 00, Praha, Czech Republic (e-mail: langrd@cvut.cz).}}

\ifdefined\preprintbuild
	\markboth{Submitted to IEEE Transactions on Parallel and Distributed Systems}{Langr: Managing Per-Thread State in C++}
\else
	\markboth{IEEE Transactions on Parallel and Distributed Systems,~Vol.~VV, No.~N, Month~YYYY}{Langr: Managing Per-Thread State in C++}
\fi

\maketitle

\begin{abstract}
Libraries used by multithreaded programs often keep per-thread state in threads created by the program. Whether such state is managed correctly depends on the mechanism for thread-local data, the threading API and its implementation, the form of the library, and how threads are reused and ended. We study this configuration space experimentally for C++ on Linux, with OpenMP in three implementations, C++ threads, POSIX threads, and oneTBB. Based on the findings, we derive guidelines for developers of libraries and programs on managing per-thread state both correctly and efficiently. Their purpose is safer multithreaded software in the future: libraries and programs that follow them can be combined regardless of how their threads are created. The recommended design needs no per-thread calls by the program, only standard C++, and a few nanoseconds per access. To be effective in practice, the guidelines are also provided as instruction files and skills for AI coding agents. In an evaluation with two large language models, they made an agent produce code that passed all checks of the study more often, at 1.2 to 2.3 times as many tokens.
\end{abstract}


\section{Introduction}
\label{sec:intro}

\IEEEPARstart{M}{ultithreading} is the primary way of exploiting shared-memory parallelism in high-performance computing (HPC) software, and a typical HPC program is not a monolith but builds on a stack of libraries. To avoid synchronization and to reuse expensive resources, both programs and libraries frequently keep \emph{per-thread state}, such as scratch buffers, caches, memory pools, lookup tables, or states of random number generators. Managing such state involves defining \emph{thread-local data}, which have a separate instance in each thread, and performing \emph{per-thread initialization and finalization}, i.e., executing some code whenever a thread starts and terminates. These are not two separate problems: per-thread initialization and finalization functions exist mostly to construct and release thread-local data, and their other uses, such as registering a thread with a runtime or setting up its execution environment, again concern state that belongs to a thread. Managing per-thread state is not particularly hard when it concerns only the code of the program itself, since its developers know where threads are created and terminated. The situation becomes much more complicated when the state belongs to a library. Some libraries manage parallelism internally and create their own threads. Many libraries, however, are called from threads created by the program; such a library cannot see where these threads start and end, and yet its per-thread state must be managed correctly.

In C++, which we consider together with Linux in this paper, a library typically keeps its per-thread state in thread-local storage and manages it either explicitly or automatically. Whether the chosen solution works as intended depends on many factors: the mechanism for thread-local data, the form in which the library is distributed and linked, the threading APIs used by the library and by the program, the implementations of these APIs, the C++ type of the state (trivial or not), whether a thread created through an API is a new operating-system (OS) thread or a reused one, which thread uses the library first, the nesting of libraries with their own per-thread state, and the way threads end. These factors form a large configuration space, and a solution that works in some configurations may silently fail in others.

Even in a single configuration, explicit management is easy to get wrong. For instance, if the main thread of an OpenMP program initializes the library for use in a sequential part, it may need to skip the per-thread initialization in a subsequent parallel region, where it continues as the primary thread of the team. The finalization is even harder: it must be executed in every thread that has used the library, but the threads of a runtime may stay alive and idle until the process exits. Libraries can avoid explicit per-thread initialization by creating their per-thread data lazily at their first use, for example in a \texttt{thread\_local} object. This, however, leaves open who releases the data and when: the destructor of such an object runs when its thread ends, which depends on the runtime and may never happen. Releasing per-thread state portably is the core of the problem and the main reason why explicit per-thread functions are still common.

The problem is not hypothetical. We have repeatedly faced it when developing implementations of nuclear structure models. LSU3shell, the implementation of the symmetry-adapted no-core shell model (SA-NCSM)~\cite{Dytrych:2016}, is a hybrid MPI+OpenMP code that uses the SU3lib library~\cite{Dytrych:2021}, which in turn uses the WIGXJPF library for evaluating Wigner symbols~\cite{Johansson:2016}. Per-thread state is present at all three levels, and each level manages it differently. SAM, a new framework for symmetry-adapted calculations within the DeepSANE ecosystem, recently switched from WIGXJPF to libwignernj~\cite{Lehtola:2026}, and yet another derived library, wigcpp~\cite{Liu:2025}, has appeared. Although these three libraries compute the same quantities, each handles per-thread state differently: explicit per-thread initialization and finalization (WIGXJPF), lazily allocated C thread-local buffers with an explicit cleanup function (libwignernj), and C++ thread-local buffers combined with explicit initialization of global state and an explicit reset of the buffers for reused threads (wigcpp). Such differences are not specific to these libraries: every library that manages per-thread state internally makes assumptions about the threads of its host program, often without stating them.

At the same time, the way software is written is changing fundamentally. Generative AI already writes a substantial share of new code~\cite{Daniotti:2026}, and autonomous coding agents have been rapidly adopted in open-source projects~\cite{Robbes:2026a,Robbes:2026b}. For per-thread state, this is a serious risk, since the models behind agents are trained on existing code, which often works only in particular configurations. Moreover, an agent writing library code cannot observe how the threads of its future host programs are created.

Coding agents are steered mainly by repository-level instruction files, such as AGENTS.md~\cite{AGENTS:md}, and by skills~\cite{AgentSkills}. Only a small fraction of these files contain performance or security guidance~\cite{Chatlatanagulchai:2025}, and we are not aware of any that address per-thread state. Guidelines for this problem are therefore needed in a precise, reusable form that coding agents can apply when they write, review, or refactor multithreaded code. The guidance must be specific, since generic instruction files may increase costs without improving the results~\cite{Gloaguen:2026}.

Such guidelines cannot be derived from the standards and specifications of the threading APIs, which leave much of the behavior of per-thread state unspecified or implementation-defined. As we discuss in \autoref{sec:related}, we are also not aware of any work that systematically studies per-thread state across threading APIs, their implementations, and library forms, or that provides guidelines for library developers, whether human or AI. This paper aims to fill this gap. Its contributions are as follows:
\begin{itemize}
\item We formulate per-thread initialization, finalization, and thread-local data as one problem of managing the per-thread state of libraries whose threads are created by a program, and we identify the factors that affect it (\autoref{sec:background}).
\item We experimentally evaluate how per-thread initialization, finalization, and thread-local data behave across the configuration space (\autoref{sec:study}). The study shows that correctness in one tested configuration rarely extends to all others.
\item Based on the results, we propose guidelines (\autoref{sec:guidelines}). Where possible, they recommend solutions that work with any threading API and implementation; where no such solution exists, they recommend solutions for well-defined subsets of configurations.
\item We provide the guidelines in a form designed primarily for AI coding agents: a publicly available set of instruction files and skills that encode the decision procedure over the configuration space, the recommended implementation patterns, the patterns to avoid, and tests that reveal configuration-dependent defects (\autoref{sec:guidelines}).
\item We evaluate the guidelines with a coding agent and two large language models on tasks in synthetic and existing libraries; with the guidelines, the agent produced code that passed all checks of the study more often, with 1.2 to 2.3 times as many tokens per run (\autoref{sec:eval}).
\end{itemize}

\section{Background}
\label{sec:background}

This section introduces the terms and mechanisms used in the rest of the paper. We focus on C++ programs on Linux, the prevailing operating system in HPC~\cite{TOP500}. C++ is the most widely used of the three predominant HPC languages, Fortran, C, and C++~\cite{Laguna:2019,Evans:2022}. How far the outcomes apply beyond C++ and Linux is discussed in \autoref{sec:discussion}.

We concentrate on OpenMP, the dominant parallel programming model in C, C++, and Fortran code~\cite{Kadosh:2023}, and on C++ threads and POSIX threads (pthreads), the threading APIs of the language standard and of the operating system. We also consider oneTBB, since the GNU implementation of the C++ parallel algorithms is built on it. Other APIs, such as Windows or C11 threads, and higher-level runtimes, such as Kokkos, HPX, or Taskflow, are mostly built on top of OS threads or of the considered APIs; the concepts below apply to them, but their specific behavior is out of scope.

\subsection{API-Level and OS-Level Threads}
\label{sec:bg:threads}

At the \emph{API level}, a thread starts and ends from the perspective of a threading API, for example, at the construction of a \texttt{std::thread} object or at the beginning of an OpenMP parallel region. At the \emph{OS level}, a thread starts when the OS creates a kernel-scheduled thread and ends when that thread exits. On Linux, each pthread maps one-to-one to a kernel thread, and all the considered APIs are implemented on top of pthreads. Thread-local storage is allocated per OS thread, whereas program logic and API semantics refer to API-level threads.

With \emph{pthreads}, the two levels coincide~\cite{POSIX:2024}. Only the initial thread is special: returning from \texttt{main} exits the process without terminating the other threads in an orderly way.

With \emph{C++ threads}, mainstream implementations on Linux create each \texttt{std::thread} or \texttt{std::jthread} as a new pthread. A function launched by \texttt{std::async} with the \texttt{std::launch::async} policy runs as if in a new thread, with fresh thread-local variables~\cite{ISO:CppDraft}. The C++17 parallel algorithms create threads in an implementation-defined way; the GNU implementation delegates them to oneTBB. Threads may thus be created by the standard library without the program creating any.

In \emph{OpenMP}, the thread that encounters a \texttt{parallel} construct becomes the primary thread of a new team, and the runtime supplies the other threads~\cite{OpenMP:6.1}. For the primary thread, a parallel region thus does not start a new thread at all. Whether the other threads are new OS threads is unspecified, but \texttt{threadprivate} values must persist between regions under certain conditions, which implementations satisfy by keeping their threads alive in a pool.

\emph{oneTBB} does not expose threads. Tasks are executed by the calling thread and by workers from a global pool, which are created lazily and kept alive. A task scheduler observer reports when a thread enters or leaves a task arena, not when it is created or terminated~\cite{oneTBB:observer}.

Consequently, all thread-local storage observes thread reuse: state survives from one API-level thread to the next, and it is automatically released, if at all, only when the OS thread exits, which may not happen before the process terminates.

\subsection{Per-Thread Initialization and Finalization}
\label{sec:bg:init}

Libraries use three basic strategies to set up their per-thread state. With \emph{explicit} initialization and finalization functions, the program must call them wherever threads that use the library start and end. This is impossible for implicitly created threads and error-prone when the library is used through another library. \emph{Lazy} initialization at the first use in a thread needs no cooperation from the program but leaves the finalization open. \emph{Hooks} run code at thread start or exit, but they exist only for some APIs and observe different events (\autoref{sec:related}). On Linux, the only exit hooks independent of the threading API of the program are the destructors of POSIX thread-specific data keys and, in practice, of C++ \texttt{thread\_local} objects. Both run when the OS thread exits, neither runs for threads alive at process exit, and there is no such start hook.

\subsection{Thread-Local Storage Mechanisms}
\label{sec:bg:tls}

The following mechanisms provide thread-local data in C and C++ programs on Linux:
\begin{itemize}
\item \texttt{\_\_thread} (compiler-specific) and \texttt{\_Thread\_local} (C11) declare variables with an instance in each OS thread. They allow only constant initialization and have no destructors. They are implemented with ELF TLS, whose blocks are set up for each thread by the dynamic linker and the threading library~\cite{Drepper:2013}.
\item C++ \texttt{thread\_local} adds dynamic initialization and destruction. Whether non-local variables are initialized at thread start or at their first use is implementation-defined~\cite{ISO:CppDraft}; GCC and Clang defer the initialization and let the C library run the destructors when the OS thread exits. The standard does not consider threads created by other APIs.
\item OpenMP \texttt{threadprivate} replicates variables in each thread of a team. When the copies are initialized and destroyed is unspecified~\cite{OpenMP:6.1}, and implementations differ, especially for class types (see \autoref{sec:related}).
\item POSIX thread-specific data keys and their C11 counterpart associate a pointer and a destructor with each thread; they are created by \texttt{pthread\_\allowbreak key\_\allowbreak create} and \texttt{tss\_\allowbreak create}~\cite{POSIX:2024}. The destructors are not called for the thread that terminates the process, for example, by returning from \texttt{main}.
\item Library abstractions are ordinary objects that hold a separate copy of the data for each thread that accesses them; a copy is created at the first access of a thread and destroyed together with the object, not when the thread ends. An example is \texttt{enumerable\_\allowbreak thread\_\allowbreak specific} of oneTBB.
\end{itemize}
All these mechanisms identify a thread by its OS thread and are unaware of API-level threads, tasks, and thread reuse.

\subsection{Library Forms and Build-Time Decisions}
\label{sec:bg:forms}

The form of a library determines when, and by whom, the decisions about threading are made:
\begin{itemize}
\item A \emph{header-only} library is compiled with the program and can adapt to its threading API, for example, by testing the \texttt{\_OPENMP} macro and choosing between \texttt{thread\_local} and \texttt{threadprivate}.
\item A \emph{compiled} library makes these decisions at its own build time. If built with OpenMP, it brings its OpenMP runtime into the program, which may use another runtime or API. Two OpenMP runtimes in one process may keep separate thread pools (\autoref{sec:study:runtimes}).
\item \emph{Static} or \emph{dynamic} linking, and loading and unloading with \texttt{dlopen} and \texttt{dlclose}, affect the TLS access model and thus when the TLS block of a library is allocated for existing threads~\cite{Drepper:2013}, whether a TLS model assumed at compile time is usable for a library loaded at runtime, and what happens with thread-local objects and their destructors when a library is unloaded while threads still exist.
\end{itemize}
Libraries may moreover be nested, so that a library acts as the program for the libraries it uses.

\section{Related Work}
\label{sec:related}

Fragments of the problem have been noticed by the standardization, runtime-systems, and software-engineering communities.

\emph{Thread-local storage semantics.} The C++ standardization committee repeatedly discussed TLS in the presence of thread reuse and task-based parallelism; for example, Boehm and Crowl warned that thread-local variables combined with thread reuse affect third-party libraries and that Intel TBB and Cilk are likely to run into this issue~\cite{Boehm:2009}. These discussions provide neither an experimental evaluation nor guidance for library developers. The OpenMP specification states that copies of \texttt{threadprivate} variables are initialized and freed at an unspecified point, leaves the order of constructor and destructor calls for class types unspecified, and guarantees that values persist between parallel regions only under several conditions~\cite{OpenMP:6.1}. Implementations differ substantially: the GNU implementation maps \texttt{threadprivate} to compiler-level TLS~\cite{GCC:libgomp}, whereas the LLVM runtime constructs the copies lazily, never for the primary thread, and destroys them only when a worker thread terminates~\cite{LLVM:kmpthreadprivate}. To our knowledge, these differences have not been studied in the peer-reviewed literature.

\emph{Thread reuse and lifecycle hooks.} Threading runtimes routinely decouple API-level threads from OS-level threads. The LLVM OpenMP runtime keeps \emph{hot teams} and a common thread pool for reuse in subsequent parallel regions~\cite{LLVM:runtimes}. Dice and Kogan noted that caching and reusing threads is not strictly sound, since thread-local storage is not reset when a physical thread is recycled~\cite{Dice:2021}. Mechanisms for running code when threads start or terminate exist for individual APIs, but they observe different events. The OpenMP tools interface (OMPT) provides thread-begin and thread-end callbacks~\cite{Eichenberger:2013}; however, it is designed for performance tools rather than libraries. The oneTBB task scheduler observer reports entering and leaving a task arena rather than the creation of an OS thread, and its exit callback may not be invoked before the process terminates~\cite{oneTBB:observer}. Some libraries therefore require every thread to register explicitly, such as the Userspace RCU library (liburcu)~\cite{Desnoyers:2012}.

\emph{Library design.} Scientific libraries handle per-thread state in various ad hoc ways. GSL passes scratch memory to its functions as workspaces allocated by the caller, so that each thread can use its own~\cite{GSL:manual}, FFTW allows the host program to supply its own parallel loop to avoid competing thread pools~\cite{FFTW:manual}, and OpenBLAS must be built for the threading model of the host program to avoid deadlocks~\cite{OpenBLAS:faq}. The design that we recommend in \autoref{sec:guidelines:lib} is close to the thread-local classes of folly~\cite{folly:ThreadLocal} and RocksDB~\cite{RocksDB:ThreadLocal}. Unlike them, our design does not rely on destructors of POSIX keys, which can crash the process after the library has been unloaded (\autoref{sec:study:forms}). To our knowledge, no peer-reviewed guidelines for designing libraries that work correctly under any host threading model have been published.

\emph{AI coding agents and parallel code.} The ability of large language models (LLMs) to generate parallel code has been evaluated on benchmarks of parallel kernels~\cite{Nichols:2024:ParEval}, and with agentic workflows for task-based parallelism~\cite{Bantel:2026}; a recent survey is provided in~\cite{Ljaljevic:2026}. These studies focus on the correctness and performance of parallel kernels, not on per-thread state, and we are not aware of any agent-oriented guidelines that target thread lifecycle or thread-local state.

\section{Experimental Study}
\label{sec:study}

This section examines how the factors outlined in \autoref{sec:intro} affect the management of per-thread state. The study consisted of nine experiments, each designed to answer one question: how API-level threads map to OS threads (E1) and when the thread-local mechanisms create and destroy instances (E2; \autoref{sec:study:threads}), how library forms (E3) and mixed runtimes (E4) change this (\autoref{sec:study:forms}), which strategies for managing per-thread state are correct (E5), also in nested libraries (E6; \autoref{sec:study:strategies}), how per-thread state behaves with tasks (E7) and what execution state threads inherit from their creator (E8; \autoref{sec:study:tasks}), and what an access to per-thread state costs (E9; \autoref{sec:study:cost}). The libraries and programs were synthetic and reduced to the per-thread state under test. Sections~\ref{sec:study:threads} to~\ref{sec:study:cost} report the findings.

\begin{figure*}[!t]
\centering
\includegraphics[width=\textwidth]{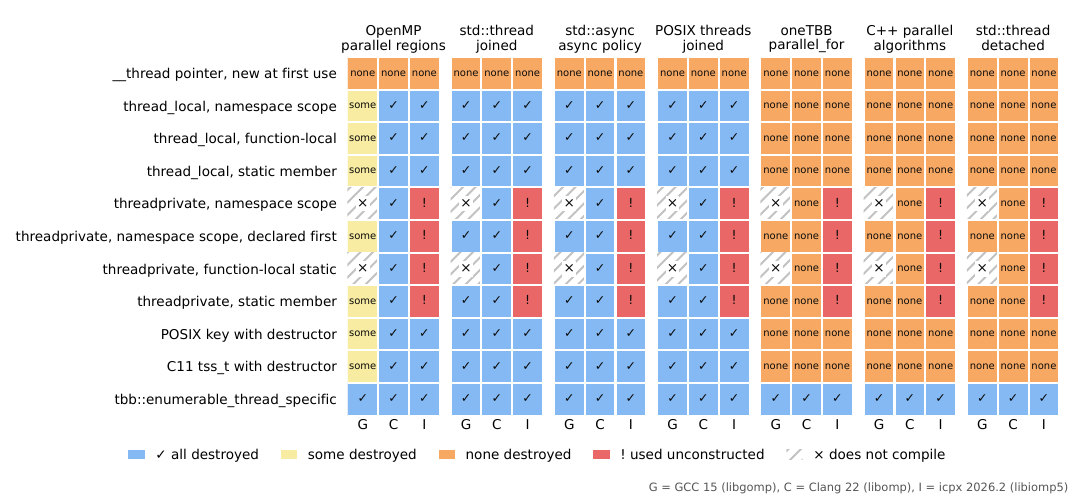}
\caption{Class-type thread-local data in threads other than the main one: whether the instances created were destroyed by the end of the process, for each mechanism, thread source, and toolchain.}
\label{fig:e2}
\end{figure*}

\subsection{Methodology}
\label{sec:study:method}

\emph{Setup.} All experiments were run in container images based on Ubuntu~26.04. We used three toolchains, each with its OpenMP runtime: GCC~15.2 with libgomp, Clang~22.1 with libomp, and icpx~2026.2 with libiomp5 (G, C, and I in the figures); they share libstdc++, so that code built by different toolchains can be combined in one process. As packaged by Ubuntu, libgomp and libstdc++ came from a pre-release version of GCC~16. Appendix~D of the supplemental material gives the remaining versions and options.

\emph{Observation and criteria.} The code under test performs a synthetic computation and checks its results against their expected values. For each relevant event, such as a global initialization or the construction, use, or destruction of per-thread state, it records the OS thread and API-level thread in which the event occurred. A \emph{probe}, a library that interposes \texttt{pthread\_create}, records how each OS thread ended. After each run, an analysis script evaluates the following criteria from the recorded events, the exit status, and a separate run under Valgrind: no use of missing, released, or destroyed state (C1); no global initialization while an earlier one is in effect (C2); no crash, abort, hang, or invalid memory access (C3); correct results (C4); no memory leak and no per-thread object \emph{lost}, i.e., undestroyed after its thread ended (C5); no per-thread object \emph{left}, i.e., undestroyed when the process ends (C6); the \emph{external effect} bound to the destruction of each object takes place (C7); and no state of an earlier API-level thread where fresh state is required (C8). Failures of C1--C4 and C8 mean that the program misbehaves. Failures of C5 and C6 mean that objects are never destroyed, so the external effects of their destruction, such as flushing a buffer, are lost, which C7 detects. Lost objects (C5) can moreover accumulate while the program runs, whereas left objects (C6) are harmless if they hold only resources that the OS reclaims at process exit, such as memory.

\emph{Runs.} Since some outcomes depend on timing, such as races with the end of the process, each configuration of E1--E8 was run three to ten times, fewer in experiments with more configurations. A criterion that failed in any run counts as failed; the nine experiments comprised 4228 configurations. The results are from a workstation with a 10-core Intel Core i9-10900X that was set up for benchmarking (no hyper-threading and a fixed frequency for time measurements). Since some outcomes depend on timing or on the number of CPUs, all experiments were repeated on a laptop with an Intel Core Ultra~7~356H (16 logical CPUs) under the Windows Subsystem for Linux (WSL2); the findings of E1--E8 hold on both machines; the machines differed only in how often the outcomes that depend on timing occurred. The study is published in two public repositories: one for reproducing it (\url{https://github.com/DanielLangr/ptstate-study}), and one with the results reported in this paper (\url{https://github.com/DanielLangr/ptstate-study-results}).

\subsection{Thread Sources and Thread-Local Mechanisms}
\label{sec:study:threads}
\label{sec:study:mechanisms}

C++ threads and pthreads create one OS thread per API-level thread, which ends with it. With libstdc++, each function launched by \texttt{std::async} with the async policy also runs in a new OS thread, which ends with the function. After a parallel region, the OpenMP runtimes keep the threads of its team and reuse them for the next region. They differ in when these workers end. When the next region has a smaller team, libgomp terminates the threads that are no longer needed, whereas libomp and libiomp5 keep them. At process exit, libgomp does not terminate its workers; the OS ends them together with the process, so their thread-exit hooks never run. In contrast, libomp and libiomp5 terminate their workers themselves during process exit, after the static objects of the program have been destroyed. Only \texttt{omp\_pause\_resource\_all} with \texttt{omp\_pause\_hard} terminates the workers of all three runtimes at a point chosen by the program; with Clang and icpx, however, some OpenMP constructs fail after such a pause. The oneTBB library, and with it the parallel algorithms, keeps one worker per CPU. At process exit, it does not wait for its workers. A worker that has not ended by then is ended by the OS together with the process, without running its thread-exit hooks. Whether this happens depends on timing. A program can call \texttt{tbb::finalize}, which is optional, to wait until all workers have ended.

\autoref{fig:e2} combines the mechanisms of \autoref{sec:bg:tls} with these thread sources. With all toolchains, \texttt{thread\_local} objects, POSIX keys, and \texttt{tss\_t} behave the same. An instance of the thread-local data is created at the first use in a thread. It is destroyed only if its OS thread ends before the process does; a thread that is still running at process exit is ended by the OS, and its instances are never destroyed. Whether an instance is destroyed therefore depends on the thread source, not on the mechanism. With GCC and OpenMP, only some instances are destroyed: those of the workers that libgomp terminated when a team shrank; the instances of the workers that remain at process exit are not. The mechanisms differ only in the main thread. This thread normally does not end before the process, since the process exits when the main function returns. At process exit, the \texttt{thread\_local} objects of the main thread are nevertheless destroyed, as the C++ standard requires. However, the destructors of POSIX keys and \texttt{tss\_t} are not called.

No form of class-type \texttt{threadprivate} data works with all three compilers under the options that we used. GCC rejects such objects with a constructor in the usual form, where the directive follows the definition. It accepts them only as static data members or with the directive between an \texttt{extern} declaration and the definition, and then treats them as \texttt{thread\_local} objects, like Clang. With icpx and its \texttt{-qopenmp} option, the objects are never constructed in threads other than the main one (cells marked ``!''), which contradicts the OpenMP specification~\cite{OpenMP:6.1}. Moreover, icpx binds the copies to the thread numbers of the runtime, not to OS threads.

The last row of \autoref{fig:e2} refers to a class of oneTBB whose objects hold a separate copy of the data for each thread. Such an object destroys the copies of all threads together with itself, so no copy is left in any column. However, it recognizes a thread by its thread ID, and a new thread can get the ID of a thread that has already ended. Such a thread does not get a fresh copy; it gets the copy of the ended thread, with the values that thread left there.

With every mechanism, values also persist on an OS thread that a runtime reuses: a later API-level thread finds the values that an earlier one left on the same OS thread.

\subsection{Library Forms and Runtimes}
\label{sec:study:forms}
\label{sec:study:runtimes}

The form of the library (static, shared with each of the three TLS models, or loaded with \texttt{dlopen}) does not change when instances are constructed and destroyed. However, it matters in four situations. First, after a library has been unloaded, a POSIX key whose destructor is in it crashes the process at the next thread exit with Clang and icpx. A library is not unloaded while a thread holds one of its \texttt{thread\_local} objects with a destructor, so these objects cause no crash. Second, a static library linked into both the executable and a shared library that hides its symbols gives every thread two states. Third, a library with initial-exec TLS loads with \texttt{dlopen} only if its thread-local variables fit into a small reserve of memory that glibc keeps in every thread for such libraries (512~bytes by default). Fourth, a header-only library that selects \texttt{threadprivate} or \texttt{thread\_local} by testing \texttt{\_OPENMP} fails to link with icpx when only some translation units are compiled with OpenMP. With the other compilers, it links only by coincidence.

We also built a library and the program by different toolchains. In a program built by Clang or icpx, the OpenMP code of all libraries runs on the runtime of the program. In a program built by GCC, however, a library built by Clang or icpx brings its own runtime, so the process has two OpenMP runtimes with separate workers. The two do not know of each other: a region of the library inside a region of the program is not treated as nested and gets its own team. A program without OpenMP that loads OpenMP libraries with \texttt{dlopen} may also end up with two runtimes, or be aborted.

\subsection{Strategies for Managing Per-Thread State}
\label{sec:study:strategies}

\begin{figure*}[!t]
\centering
\includegraphics[width=\textwidth]{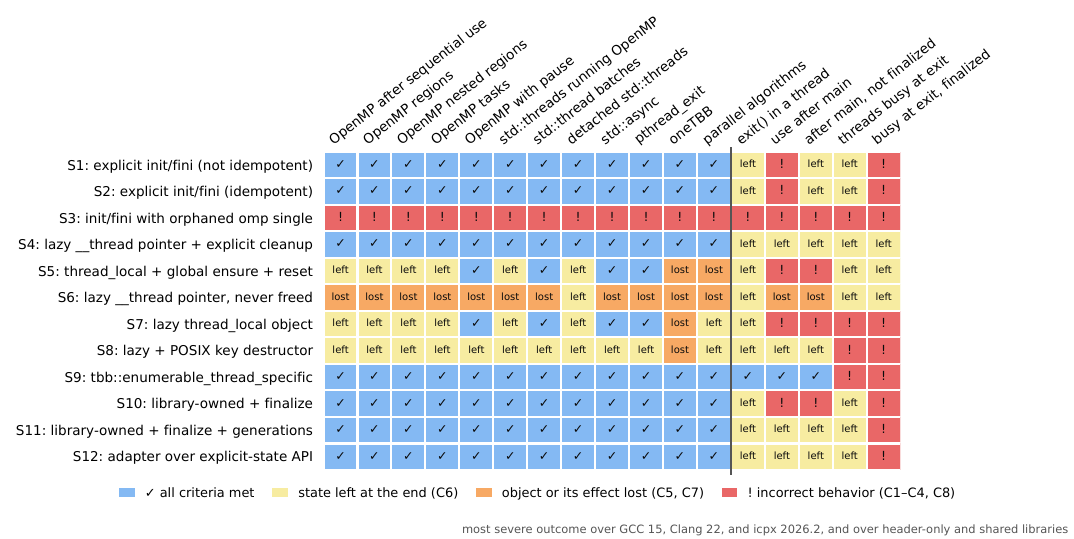}
\caption{Outcome of each strategy in each program scenario by the criteria of \autoref{sec:study:method}: the most severe one over the three toolchains and over header-only and shared libraries. Where a strategy requires per-thread calls, the programs make them in every API-level thread. The five columns after the rule are the exit scenarios.}
\label{fig:e5}
\end{figure*}

The core experiment examined a library that keeps a per-thread state and a global state, i.e., data created once and shared by all threads. This combination is common in practice, and the order in which the two are created and released matters. Every use of the library needs both, and the library manages them by one of 12 strategies:
\begin{itemize}
\item[S1] Explicit global and per-thread initialization and finalization. A repeated per-thread initialization in one thread creates a new state and loses the previous one.
\item[S2] S1 with an \emph{idempotent} per-thread initialization, i.e., one that preserves an already initialized state.
\item[S3] Per-thread functions that also initialize and finalize the global state in an orphaned \texttt{omp single} construct.
\item[S4] A state created at the first use, kept in a \texttt{\_\_thread} pointer, and released by an explicit cleanup function.
\item[S5] A \texttt{thread\_local} state with an explicit global initialization and a reset function, which returns the state of the calling thread to its initial values.
\item[S6] S4 without any release.
\item[S7] A \texttt{thread\_local} state created at the first use.
\item[S8] A state released by the destructor of a POSIX key.
\item[S9] States in an \texttt{enumerable\_thread\_specific} object owned by the library.
\item[S10] A \emph{library-owned} state, created at the first use and recorded in a registry that is never destroyed. A state is released when its OS thread ends, by the destructor of a \texttt{thread\_local} object. The states of threads that have not ended are released together by a process-level finalization function, which the program calls once.
\item[S11] S10 with two additions (\autoref{fig:owned}): a generation counter, by which a thread recognizes that the finalization has released its state, and the pointer to the state kept in a thread-local variable with a trivial destructor.
\item[S12] An \emph{adapter}: S11 implemented outside the library, on top of an interface with explicit state passing.
\end{itemize}
Each strategy was tested in 17 program scenarios. Twelve covered the thread sources of \autoref{sec:study:threads}, including nested regions, tasks, pauses, and detached threads. Five were \emph{exit scenarios}. In one, a thread other than the main one calls \texttt{exit}. In the others, the library is still in use when \texttt{main} returns: by a destructor of a static object, or by two detached threads. Each of these two cases was run twice: the program either finalizes the library at the end of \texttt{main}, as in all other scenarios, or skips the finalization. With three library forms and libraries built by another toolchain than the program, the experiment had 2745 configurations. The three forms were header-only, shared, and loaded with \texttt{dlopen} and unloaded with \texttt{dlclose}; \autoref{fig:e5} summarizes the first two. A library linked statically into the executable was not run separately; its code and thread-local data are in the executable, as in the header-only form. With the third form, the results differ only with Clang and icpx, with which \texttt{dlclose} removes the library from the memory of the process unless a thread holds one of its \texttt{thread\_local} objects with a destructor (\autoref{sec:study:forms}); with GCC, the libraries of the study stay there. S8 then crashes when a thread that used the library ends after the unloading, and the global state of S4 and S6, which is never destroyed, is reported as lost (C5).

In the whole experiment, no strategy meets all criteria in all scenarios. The following four observations summarize its results.

\emph{Thread-exit hooks are not sufficient.} A state that is released only by a destructor at the end of its thread (S5, S7, S8) is left in every thread that is still running at process exit: in the workers of libgomp and oneTBB, in detached threads, and, with POSIX keys, in the main thread. An external effect of the release (C7) is then missing as well, unless the program triggers it by a call, as with the reset function of S5.

\emph{Per-thread functions are fragile.} S1 and S2 work only if the program calls the functions in every API-level thread. With oneTBB, a state has to be created and released in every task; a task scheduler observer does not help, since it reports that a worker leaves an arena, not that its work has ended. With S1, initializing the primary thread of each OpenMP team again, a natural way to write a program, loses a state. S3 fails in every scenario: a thread that is already initialized skips the \texttt{single} construct, which makes the program hang, and threads of other APIs each initialize the global state. Nesting multiplies these defects: a library that wrapped another one in the manner of S3 initialized the global state of the inner library repeatedly and used it after it had been freed, whereas an adapter (S12) met all criteria.

\emph{State reachable from the library can be released without the threads.} S9--S12 need no per-thread calls, so they also work for threads that the program does not control. They meet all criteria outside the exit scenarios in all library forms, and S9, S11, and S12 also when built by another toolchain than the program.

\emph{At process exit, a thread may still use what has been destroyed.} A use after \texttt{main} fails with S5, S7, and S10, because the \texttt{thread\_local} objects of the main thread are destroyed before the destructors of static objects run. It works with S11 and S12, which keep the pointer in a variable with a trivial destructor and recreate a released state. Threads that use the library while the process exits use destroyed objects with every strategy that destroys something during static destruction (S7--S9). When the program finalizes the library while they run, they use released state (S1, S2, S10--S12). The process-level finalization thus has a precondition: no other thread may be using the library, that is, executing one of its functions, when it is called. The library cannot check this; the program has to ensure it. When a thread other than the main one calls \texttt{exit}, the state of the main thread is left with every strategy except S9.

\begin{figure*}[!t]
\centering
\includegraphics[width=\textwidth]{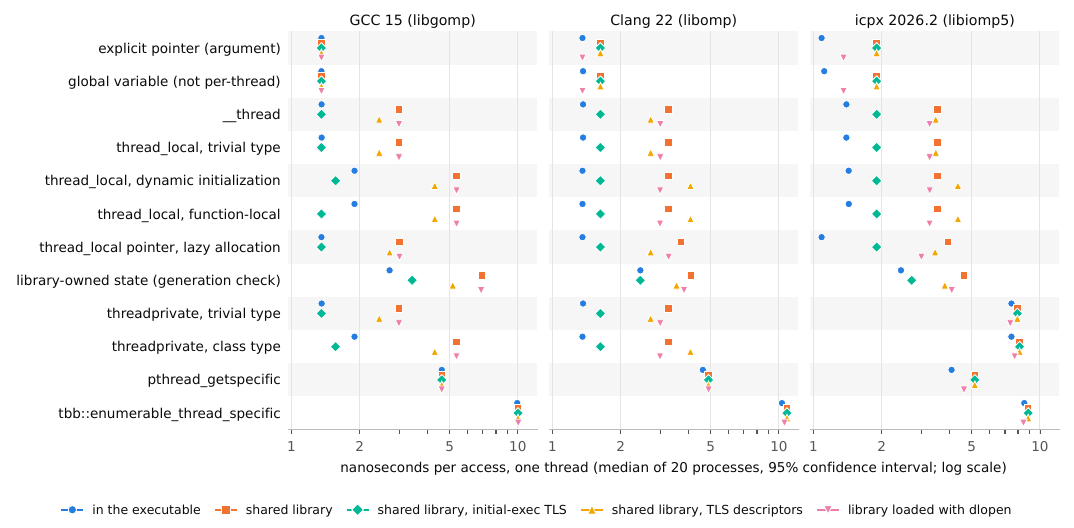}
\caption{Time of one access to per-thread state through a non-inlined accessor function, for each way of access, library form, and toolchain.}
\label{fig:e9}
\end{figure*}

\subsection{Tasks and Execution State}
\label{sec:study:tasks}

With APIs that provide tasks, per-thread state may change at a task scheduling point. A task that keeps a reference to such state across this point then reads the data of another task. This holds for OpenMP tasks in all runtimes and for oneTBB task groups. At \texttt{taskyield}, only libomp and libiomp5 switch tasks, so the defect is invisible when the code is tested only with GCC. Because OpenMP and oneTBB reuse their threads, a partial result accumulated in a \texttt{thread\_local} variable was wrong unless it was reset at the start of every parallel region or task.

New OS threads inherit the execution state of their creator, that is, the settings that the system keeps for each thread, such as the floating-point rounding mode. A later change by the main thread therefore does not reach the workers of libgomp and oneTBB, whereas libomp and libiomp5 copy the rounding mode at every region. Lazy registration with a model of a runtime such as liburcu~\cite{Desnoyers:2012}, undone at thread exit, left pool threads registered, so the synchronization never returned. Registration at the boundaries of API-level threads worked.

\subsection{Cost of Access}
\label{sec:study:cost}

\autoref{fig:e9} shows the cost of twelve ways of access in five library forms. A loop obtains the state through an accessor function and increments a counter in it, in 1 and 8 threads. Each reported time therefore includes the increment and is an upper bound of the time of the access itself. The accessor is not inlined, as when it is called across a library boundary. To counter the effect of the memory layout~\cite{Mytkowicz:2009}, each configuration was measured in 20 separate processes. Each process shifts its heap and stacks by random offsets, and we report the median. In the executable, ELF TLS takes about the same time as a pointer argument (1.1 to 1.4\,ns). In a shared library, it costs 1.6 to 1.9\,ns more, less with TLS descriptors. The initial-exec model removes the difference but is unsuitable with \texttt{dlopen}. The accessor of library-owned state (S11) costs 2.4 to 2.7\,ns in the executable and 3.8 to 6.9\,ns in a shared library. Access through POSIX keys and \texttt{enumerable\_thread\_specific} costs 4.1 to 10.9\,ns, and so does access through \texttt{threadprivate} variables with icpx. In all cases, the cost of an access matters only for functions that themselves take a few nanoseconds.

\section{Guidelines}
\label{sec:guidelines}

The guidelines below follow from the findings of \autoref{sec:study}. They are addressed to the developers of libraries (L1--L10) and of the programs that use them (P1--P5), and complemented by guidelines for testing (T1--T3). The guidelines for programs also apply to a library that uses another one.

\label{sec:guidelines:classes}

The first step is to determine which of four kinds of state is needed, since they require different solutions. (1)~\emph{Reusable data}, such as scratch buffers, caches, and memory pools, do not affect the results; they may live as long as the OS thread and may be reused by successive API-level threads and tasks, provided that no use spans a task scheduling point. (2)~\emph{Data of one API-level thread}, such as partial results or an error state, must not be inherited by the next API-level thread on the same OS thread. (3)~\emph{Data of one task} must not be shared with other tasks that the same thread executes in the meantime. (4)~\emph{Per-thread actions}, such as registering a thread with another runtime or setting its execution state, are not data of the library.

Guidelines L1--L6, L9, and L10 concern reusable data, L7 the data of one API-level thread or of one task, and L8 per-thread actions.

\subsection{Guidelines for Libraries}
\label{sec:guidelines:lib}

\emph{L1: Provide an interface with explicit state passing.} A library should always provide functions that take the per-thread state as an argument, together with functions that create a state and release it from any thread. This interface makes no assumption about threads, has the lowest cost of access (\autoref{sec:study:cost}), and allows a program or another library to manage the state on its own (P2). Since a state can be released from any thread, the program can also release the states of threads that never end, such as the workers of a thread pool. Appendix~A of the supplemental material shows an example of such an interface with a program that uses it.

\emph{L2: Let the library own the state that it hides.} For reusable data, a library may also offer functions without a state argument. They are easier to use, because the program does not have to create a state in every thread and pass it to every call. The library should then manage the state as in \autoref{fig:owned}, which implements S11 of \autoref{sec:study:strategies}. The program then makes no per-thread calls, so the library also works in threads that the program cannot reach, such as the workers of oneTBB, of the parallel algorithms, or of another library (\autoref{sec:study:strategies}). Unlike a plain \texttt{thread\_local} object, this design lets the finalization release the states of threads that have not ended, which is needed when releasing a state has an effect other than freeing memory (L3). The generation counter prevents the use of a released state after the finalization; a thread that uses the library again creates a new state. The per-thread pointer has no destructor, so the library also remains usable after the thread-local objects of a thread have been destroyed. A state that a thread creates that late is released only by the finalization. The price is an access that is slower by a few nanoseconds (\autoref{sec:study:cost}), states that are kept until their thread ends or the library is finalized, and a library that is not unloaded while a thread that used it is running (\autoref{sec:study:forms}). Appendix~A also shows a complete library of this form with a program that uses it.

\begin{figure}[!t]
\begin{lstlisting}[columns=fixed,basewidth=0.59em,basicstyle=\scriptsize\ttfamily,aboveskip=4.9pt]
struct Registry {                    // states of all threads
  std::mutex m;
  std::unordered_set<State*> states;
};

Registry& registry() {
  static Registry* r = new Registry;       // never destroyed
  return *r;
}

std::atomic<long> generation{0};

struct Slot { State* state; long gen; };
thread_local Slot slot{};               // trivial destructor

struct Owner {
  ~Owner() {                                // at thread exit
    if (!slot.state) return;
    Registry& r = registry();
    std::lock_guard lock(r.m);
    if (slot.gen == generation && r.states.erase(slot.state))
      delete slot.state;              // if not yet finalized
    slot.state = nullptr;
  }
};

State& own_state() {  // state accessor for library functions
  if (!slot.state || slot.gen != generation) {
    thread_local Owner owner;
    std::unique_ptr<State> s(new State);
    Registry& r = registry();
    std::lock_guard lock(r.m);
    r.states.insert(s.get());
    slot = {s.release(), generation};
  }
  return *slot.state;
}

void finalize() {    // when no other thread uses the library
  Registry& r = registry();
  std::lock_guard lock(r.m);
  for (State* s : r.states) delete s;
  r.states.clear();
  ++generation;
}
\end{lstlisting}
\caption{Library-owned per-thread state (guideline L2) in standard C++. The functions of the library obtain the state of the calling thread from \texttt{own\_state} at each call; the program may call \texttt{finalize}. Global data of the library, which are created at the first use and released by \texttt{finalize}, are omitted. The destructor of \texttt{State} must not call functions that call \texttt{own\_state} or \texttt{finalize}. The code belongs in the namespace of the library, and only \texttt{finalize} needs to be part of its interface.}
\label{fig:owned}
\end{figure}

\emph{L3: Require the finalization unless it frees only memory, and document its precondition.} The process-level finalization function, such as \texttt{finalize} in \autoref{fig:owned}, has a precondition: no other thread may be using the library when it is called. Otherwise, such a thread uses a released state; the library cannot check this, and a generation counter does not prevent it (\autoref{sec:study:strategies}). The program has to ensure it (P3). The function is also the only place where the states of threads that never end are released. If releasing a state has external effects other than freeing memory, the finalization is required. The library should then also provide a function that a thread calls to perform the effect for its own state (L4). It is meant for threads that the program cannot join before the finalization, whose states the finalization does not cover. If the states hold only memory, the call may be optional, since the OS reclaims the memory at process exit. The documentation should give the precondition and say whether the call is required.

\emph{L4: Let nothing that must happen depend on a thread-exit hook.} Destructors of \texttt{thread\_local} objects and of POSIX keys run at a time that depends on the runtime, possibly never (\autoref{sec:study:threads}). They are suitable for releasing a state sooner, as the destructor of \texttt{Owner} does in \autoref{fig:owned}, where the finalization releases the states that remain. An effect that must take place belongs in the finalization function or in an explicit call.

\emph{L5: Destroy nothing during static destruction.} Global state, registries, and containers of per-thread states, including \texttt{enumerable\_thread\_specific}, should be kept in objects that are never destroyed, and their contents should be released only by the finalization function. Worker threads may still run, and their exit hooks may be executed, after the static objects of the library have been destroyed (\autoref{sec:study:threads}, \autoref{sec:study:strategies}).

\emph{L6: Keep exported per-thread functions idempotent and free of OpenMP constructs.} If a library does export per-thread initialization and finalization functions, a repeated initialization in one thread must be harmless. Neither function may contain a worksharing construct, perform global initialization or finalization, or otherwise assume that its callers form one team (\autoref{sec:study:strategies}).

\emph{L7: Do not keep state of an API-level thread or of a task in thread-local storage.} Thread-local data outlive API-level threads and are shared by all tasks that a thread executes. State of an API-level thread or of a task should therefore be owned by the caller and passed explicitly. If it is thread-local nevertheless, the library needs an explicit reset that the program calls at the start of every API-level thread or task. References into thread-local data must not be held across task scheduling points (\autoref{sec:study:tasks}).

\emph{L8: Do not assume the execution state of a thread, and scope per-thread actions.} Some libraries change the calling thread itself: they set its execution state or register it with another runtime. Such a change should be made and undone within one call or one explicit scope. A library whose results depend on the execution state should therefore set it before its own computations and restore it afterwards. A registration should not be made lazily with the undoing left to a thread-exit hook, since the threads of a pool then remain registered (\autoref{sec:study:tasks}).

\emph{L9: Avoid mechanisms that are tied to a runtime or to the loader.} These are \texttt{threadprivate} data (\autoref{sec:study:mechanisms}, \autoref{sec:study:cost}), selecting the mechanism in a header by the \texttt{\_OPENMP} macro (\autoref{sec:study:forms}), destructors of POSIX keys, and the initial-exec TLS model in libraries that may be loaded with \texttt{dlopen}.

\emph{L10: Assume neither a single copy of the library nor a particular runtime.} A static library linked into the executable and into shared libraries that hide its symbols gives every thread several states (\autoref{sec:study:forms}). A program that unloads a library should finalize it first, since the finalization cannot be called afterwards. Objects that the library never destroys (L5), such as the registry in \autoref{fig:owned}, are lost by the unloading even then. A library with its own parallel regions must not assume which OpenMP runtime executes them or that they are nested in those of its caller; both are decided when the program is loaded.

\subsection{Guidelines for Programs}
\label{sec:guidelines:prog}

\emph{P1: If a library requires per-thread initialization and finalization, perform them at the start and at the end of every API-level thread.} This also holds for every thread of every OpenMP parallel region and, where threads are out of reach, for every task. A thread that is already initialized, such as the primary thread of an OpenMP team after a use in the sequential part, must be skipped if the per-thread initialization is not idempotent. The task scheduler observers of oneTBB are not suitable for these calls, since the exit callback is not guaranteed for every worker (\autoref{sec:study:strategies}).

\emph{P2: Wrap a library that requires per-thread initialization and finalization in an adapter over its interface with explicit state passing.} When these calls are scattered over a program and the libraries that it uses, they cause the defects observed with repeated initialization and with nested libraries (\autoref{sec:study:strategies}). If the library has an interface with explicit state passing (L1) but does not manage the states itself (L2), the program should implement L2 (\autoref{fig:owned}) as an adapter on top of this interface and use the library only through the adapter.

\emph{P3: Finalize libraries only when their precondition holds.} The process-level finalization of a library (L3) may be called at the end of \texttt{main} when all threads that use the library have been joined or are idle workers of a pool. Otherwise, a finalization that releases only memory should be omitted. A finalization with an external effect cannot be omitted (\autoref{sec:study:strategies}). The program then has to make the precondition hold by joining its threads, by waiting for detached threads, or by ending the workers of the runtime (P4). Threads that it cannot end should call the per-thread function of the library (L3) when their work is done. A thread other than the main one should not end the process by \texttt{exit}: the state of the main thread is then left, and its external effect does not take place.

\emph{P4: Use the means of the runtime to end its threads at a defined point.} Where the resources held by worker threads must be released before the end of the process, \texttt{omp\_pause\_resource\_all} with \texttt{omp\_pause\_hard} terminates the workers of all three OpenMP runtimes and \texttt{tbb::finalize} those of oneTBB, so that their thread-exit hooks run at that point (\autoref{sec:study:threads}). With Clang and icpx, however, some OpenMP constructs failed after a hard pause; these failures had already been reported to the LLVM project~\cite{LLVM:issue154201}. A hard pause is therefore best placed where the process no longer uses OpenMP, and code that uses OpenMP after it should be tested with each toolchain.

\emph{P5: Set per-thread execution state in the threads that need it.} Execution state set by the main thread can reach the threads of a pool only if the pool is created afterwards. A later change does not reach them, except for the floating-point environment with some runtimes. A program that depends on such state should set it at the start of each parallel region or task (\autoref{sec:study:tasks}).

\subsection{Guidelines for Testing}
\label{sec:guidelines:test}

\emph{T1: Test with more than one OpenMP runtime.} The libgomp runtime differs from libomp and libiomp5 in when worker threads end, in whether tasks are switched at \texttt{taskyield}, and in what the workers inherit. Each hides defects that the other reveals (\autoref{sec:study:threads}, \autoref{sec:study:tasks}).

\emph{T2: Include the scenarios in which per-thread state fails.} Tests of a library with per-thread state should use it in the sequential part before the first parallel region, in regions whose teams shrink and grow, from threads of another API and from a thread pool, from tasks with scheduling points, and, where the library allows it, after \texttt{main} and from threads that are still running at process exit (\autoref{fig:e5}, \autoref{sec:study:tasks}).

\emph{T3: Count the states; do not only check for leaks.} A state left in a worker thread at process exit is still reachable; in our runs, Valgrind reported none of them as definitely lost. A test should therefore count the states that are created and released, as the study does (\autoref{sec:study:method}), and it should be run under a memory checker as well, which reports a use of a released state directly.

\subsection{Form for Coding Agents}
\label{sec:guidelines:agents}

The guidelines are maintained in a public repository (\url{https://github.com/DanielLangr/ptstate-guidelines}) in a form for coding agents. A short instruction file of fewer than 600 words contains the classification above and one line for each guideline; an agent reads it at the start of every task. Skills, which the agent loads only when a task needs them, contain what does not fit into one line: reference implementations, a checklist for reviewing existing code, and test scenarios. Each rule refers to the finding of the study that supports it.

\section{Evaluation of the Guidelines}
\label{sec:eval}

We let a coding agent solve tasks that involve per-thread state with and without the guidelines, and checked the resulting code in the configurations of \autoref{sec:study}.

\emph{Setup.} The agent was Claude Code~2.1 with two models: Claude Sonnet~5.5~\cite{Anthropic:Sonnet5.5}, a hosted proprietary model, and \mbox{Qwen3.8-27B}~\cite{Qwen:3.8}, an open-weight model that we hosted ourselves. Six tasks were synthetic and derived from the experiments of \autoref{sec:study}. The agent had to implement per-thread state in a library, refactor a library with per-thread functions, use such a library in a parallel program, and repair three defects known from the study: in nested libraries, in the selection of the mechanism, and with OpenMP tasks. In two tasks on existing code, SU3lib (\autoref{sec:intro}) and u3lib~\cite{Langr:2026}, it had to make the library usable from threads other than OpenMP threads. A control task without per-thread state was included to measure the cost of the guidelines where they were not needed. The task descriptions were written as requests or problem reports of users. They did not list the scenarios or the criteria of the checks, and the agent could build and test its code with GCC only. Each task was run in three conditions: with nothing added (\emph{control}), with one generic sentence that asks for correct and portable per-thread state (\emph{hint}), and with the guidelines installed (\emph{guidelines}). The evaluation used version~0.1 of the guidelines~\cite{Langr:guidelines}; the later additions and corrections (Appendix~B) left the recommended design unchanged.  Because a language model chooses its output partly at random, each task was run ten times in each condition with Claude Sonnet~5.5 and five times with Qwen3.8-27B (because of its much longer sessions). The tasks on existing code, whose sessions were several times longer, were run with Claude Sonnet~5.5 only and without the hint. The delivered code was built with the three toolchains and checked by the criteria C1--C8. A run is successful if its code passes in all configurations in which a reference solution that follows the guidelines passes. The criteria were those of the study, unchanged. Success therefore also requires that no per-thread state is left at process exit (C6), which is harmless when the state holds only memory (\autoref{sec:study:method}). Appendix~B of the supplemental material gives the details of the tasks and the checks, and the results for each task.

\emph{Results.} With Qwen3.8-27B, 8 of the 30 runs of the synthetic tasks (six tasks, five runs each) failed without the guidelines, 6 with the hint, and none with the guidelines. Under the null hypothesis that the guidelines have no effect, the probability of a split at least this uneven ($p$-value) is 0.004 against no help and 0.019 against the hint (exact Cochran--Mantel--Haenszel test stratified by task). Claude Sonnet~5.5 solved the synthetic tasks mostly without help (2, 1, and 0 of 60 runs failed). In the SU3lib task, however, all ten of its runs failed without the guidelines and one with them ($p$-value 0.0001, Fisher's exact test). In the u3lib task, all runs succeeded in both conditions; this task could not show an effect of the guidelines, since its checks cannot detect state left in threads at process exit. All 28 unsuccessful runs of the evaluation failed in ways known from \autoref{sec:study}: 22 left per-thread state at process exit, among them all 11 of the SU3lib task; 3 lost a never-destroyed object when the library was unloaded (the solutions with the guidelines keep such an object as well, but their library is not unloaded); and 3 crashed or computed wrong results, all with Qwen3.8-27B, without the guidelines, and in sessions that reached the time limit. With only these three counted as failures, the differences between the conditions are not significant ($p$-values 0.5 against no help and 1 against the hint). Although not told to, the agent opened the skills of the guidelines in 108 of the 110 runs in which they were present and the task involved per-thread state, and in no run of the control task. Its solutions then followed L2 (\autoref{fig:owned}) almost without exception, whereas the designs varied with the task and the model without the guidelines. A run with the guidelines needed 1.16 times as many tokens as a run without them with Claude Sonnet~5.5 and 1.55 times with Qwen3.8-27B (medians over the synthetic tasks), and 1.28 and 2.27 times in the two tasks on existing code. In the control task, there was no difference.

\emph{Implications and limitations.} Without the guidelines, the outcome depended on the model and on the code. Claude Sonnet~5.5 failed mostly on existing code. The hint, a generic sentence about portability, did not prevent the failures. The benefit of the guidelines was mostly that no per-thread state was left at process exit, at the price of more tokens. The evaluation has clear limits. We used one agent and two models, each in one version. The author of the guidelines also wrote the tasks and the reference solutions, which define success, and is a co-author of both existing libraries. The guidelines were written with the help of models of the same family as Claude Sonnet~5.5 (see the Acknowledgments). The SU3lib task did not say that no state may be left at process exit; whether stating this requirement alone would have had the same effect was not examined. In a pilot in which the descriptions of the synthetic tasks listed the requirements, Claude Sonnet~5.5 succeeded in all runs without the guidelines as well (Appendix~B). The results therefore show that the guidelines can make the difference between failure and success, but not how often they do so in general, nor whether they cover problems that the study did not foresee.

\section{Discussion}
\label{sec:discussion}

\emph{Differences allowed by the specifications.} Except for two defects (\texttt{threadprivate} objects with icpx and the hard pause with Clang and icpx, \autoref{sec:study:mechanisms}), the differences between the implementations observed in \autoref{sec:study} are allowed by the specifications~\cite{OpenMP:6.1,ISO:CppDraft,POSIX:2024}. They are therefore not bugs that can be expected to be fixed, and a library has to cope with them. All the mechanisms bind state to OS threads, and no notification of the end of a thread exists that is independent of the threading API. The guidelines therefore remove the dependence on such hooks instead of looking for a better one.

\emph{Open situations.} Some situations have no solution that is independent of the program. An effect needed when a thread stops using a library requires a call (L4). A library cannot release the states of threads that still use it at process exit, since these threads could then use a released state (L3, L5); the OS reclaims only the memory of these states. No considered API offers storage bound to API-level threads or tasks (L7). A library that hides its per-thread state behind per-thread initialization and finalization functions cannot be wrapped in an adapter (P1, P2).

\emph{Limitations.} The study covers Linux on x86-64 with glibc and libstdc++, three toolchains, and two versions of oneTBB. Other standard libraries, operating systems, and runtimes with user-level threads, such as HPX, may behave differently. The libraries and programs of the study were synthetic models of existing designs. The scenarios excluded \texttt{fork}, thread cancellation, signal handlers, and fully static executables. Since each configuration was run only three to ten times, a failure that depends on timing may have been missed where all runs passed. The times of access come from microbenchmarks, not from applications. Some of the observed behavior is unspecified and may change with new releases; the guidelines are designed not to depend on it.

\emph{Other languages.} The guidelines are formulated for C++. How they relate to other languages remains to be examined; Appendix~C of the supplemental material outlines what we expect for C, Fortran, Python, and Rust.

\section{Conclusion}
\label{sec:conclusion}

Thread-local data and per-thread initialization and finalization are one problem: managing the state that a library keeps for each thread of a program that it does not control. We examined it experimentally on Linux, across the mechanisms for thread-local data, three compilers with their OpenMP runtimes, C++ threads, pthreads, oneTBB, the forms of a library, and twelve strategies for managing the state. Only the strategies that keep the state reachable from the library and release it by a call were correct with every source of threads without per-thread calls by the program. None of the examined mechanisms gave cheaper access than a pointer passed explicitly.

From these results, we derived guidelines for libraries, programs, and testing. Their core is an interface with explicit state passing, per-thread state owned by the library and implemented in standard C++, a process-level finalization with a documented precondition, and the rule that nothing that must happen may depend on a thread-exit hook. The guidelines are also provided in a form for coding agents. With the guidelines and an open-weight model, a coding agent produced code that passed all checks of the study in all 30 attempts on synthetic tasks, compared with 22 without them; with a proprietary model, this number rose from 0 to 9 of 10 attempts for an existing library, where the code without the guidelines left per-thread state at process exit. A run with the guidelines needed 1.2 to 2.3 times as many tokens.

\section*{Acknowledgments}

The self-hosted model of the evaluation was run on the computing cluster of the Faculty of Information Technology, Czech Technical University in Prague. The author used the AI coding agent Claude Code (Anthropic) with the models Claude Fable~5.2 and Claude Opus~5.5 throughout this work: to write the programs and the analysis scripts of the study and of the evaluation, to write the guidelines, and to draft and revise the text and the figures of all sections of this paper. The author designed the study, directed and reviewed this work, and is responsible for the content of the paper.

\bibliographystyle{IEEEtran}
\bibliography{references}

\vfill

\ifdefined\preprintbuild
	

\section*{Supplementary material}

# Supplemental Material: Managing Per-Thread State in C++ Across Threading APIs and Implementations: An Experimental Study and Guidelines

Daniel Langr

This document complements the paper. Sections and figures referred to by a number, and the labels E1–E9, C1–C8, S1–S12, L1–L10, P1–P5, and T1–T3, are those of the paper.

## APPENDIX A
## EXAMPLES OF A LIBRARY AND A PROGRAM

This appendix shows two complete examples of a library and a program that uses it. In the first, the library has an interface with explicit state passing (L1). In the second, the library owns the state (L2). Both libraries provide one function, `compute`, which uses a state as a scratch buffer, and both programs do the same work. The function `live_states` is not part of either design; it only lets the examples print how many states exist. The source files, `example_l1.cpp` and `example_l2.cpp`, are part of the supplemental material.

### *A. Explicit State Passing (L1)*

```cpp
// A library with an interface with explicit state, and a program that uses it.
// The program creates the states, passes them to the library, and releases them.
#include <atomic>
#include <cstdio>
#include <future>
#include <thread>
#include <vector>

// ===================== the library (interface) =====================
namespace mylib {
class State {  // created and released by the caller, in any thread
 public:
  State();
  ~State();
  State(const State&) = delete;
  State& operator=(const State&) = delete;

 private:
  std::vector<double> scratch;  // here, a scratch buffer
  friend double compute(State&, double);
};
double compute(State& s, double x);  // uses the given state; one call at a time for each state
long live_states();                  // for this demonstration: states that exist now
}  // namespace mylib

// ===================== the library (implementation) =====================
namespace mylib {
namespace {
std::atomic<long> n_states{0};
}  // namespace

State::State() : scratch(16) { ++n_states; }
State::~State() { --n_states; }

double compute(State& s, double x) {
  for (std::size_t i = 0; i < s.scratch.size(); ++i) s.scratch[i] = 2.0 * x;
  return s.scratch[0] + 1.0;  // 2x + 1
}

long live_states() { return n_states; }
```

```cpp
}  // namespace mylib

// ===================== the program =====================
// A function of the program that calls the library has to receive the state as well.
double step(mylib::State& s, int i) { return mylib::compute(s, i); }

int main() {
  double sum = 0.0;
  {
    mylib::State s;  // the state of the main thread
    sum += mylib::compute(s, 1.0);
    std::printf("after␣the␣main␣thread:␣␣␣␣␣␣%ld␣state(s)\n", mylib::live_states());

    #pragma omp parallel num_threads(4) reduction(+ : sum)
    {
      mylib::State t;  // one state for each thread of the region
      #pragma omp for
      for (int i = 0; i < 1000; ++i) sum += step(t, i);  // threads of OpenMP
    }  // the four states are released here
    std::printf("after␣the␣parallel␣region:␣␣%ld␣state(s)\n", mylib::live_states());

    std::vector<std::thread> threads;
    for (int k = 0; k < 3; ++k)
      threads.emplace_back([] {  // C++ threads
        mylib::State t;
        mylib::compute(t, 2.0);
      });
    for (auto& t : threads) t.join();
    std::printf("after␣three␣joined␣threads:␣%ld␣state(s)\n", mylib::live_states());

    auto f = std::async(std::launch::async, [] {
      mylib::State t;
      return mylib::compute(t, 3.0);
    });
    sum += f.get();
    std::printf("after␣std::async:␣␣␣␣␣␣␣␣␣␣␣%ld␣state(s)\n", mylib::live_states());

    sum += mylib::compute(s, 4.0);  // the main thread again, with its state
    std::printf("after␣another␣use:␣␣␣␣␣␣␣␣␣␣%ld␣state(s),␣sum␣=␣%.0f\n", mylib::live_states(), sum);
  }  // the state of the main thread is released here
  std::printf("at␣the␣end:␣␣␣␣␣␣␣␣␣␣␣␣␣␣␣␣␣%ld␣state(s)\n", mylib::live_states());
}
```

The state is a class that the program creates and destroys, and the library keeps no per-thread data. The program calls the library from the main thread, from an OpenMP parallel region with four threads, from three C++ threads, and from a function launched by `std::async`. Each of these threads creates its own state and releases it when it is done. Built with GCC 15.3, Clang 22.1, and icpx 2026.2, the program prints:

```
after the main thread:      1 state(s)
after the parallel region:  1 state(s)
after three joined threads: 1 state(s)
after std::async:           1 state(s)
after another use:          1 state(s), sum = 1000019
at the end:                 0 state(s)
```

After each part, only the state of the main thread exists, and none exists at the end. The library needs no finalization. The price is paid in the program. The combined `parallel for` construct is split, so that each thread of the region can declare its state. The function `step` of the program takes a state only to pass it on to the library. Every parallel region and every thread creates and releases a state again.

## *B. Library-Owned State (L2)*

```cpp
// A library with library-owned per-thread state, and a program that uses it.
// The program makes no per-thread calls; it only may call finalize() at its end.
#include <atomic>
#include <cstdio>
#include <future>
#include <memory>
#include <mutex>
#include <thread>
#include <unordered_set>
#include <vector>
```

```cpp
// ===================== the library (interface) =====================
namespace mylib {
double compute(double x);  // uses the state of the calling thread
void finalize();           // optional; only when no other thread uses the library
long live_states();        // for this demonstration: states that exist now
}  // namespace mylib

// ===================== the library (implementation) =====================
namespace mylib {
namespace {

std::atomic<long> n_states{0};

struct State {  // the per-thread state: here, a scratch buffer
  std::vector<double> scratch;
  State() : scratch(16) { ++n_states; }
  ~State() { --n_states; }
};

struct Registry {  // states of all threads
  std::mutex m;
  std::unordered_set<State*> states;
};
Registry& registry() {
  static Registry* r = new Registry;  // never destroyed
  return *r;
}
std::atomic<long> generation{0};
struct Slot { State* state; long gen; };
thread_local Slot slot{};  // trivial destructor

struct Owner {
  ~Owner() {  // at thread exit
    if (!slot.state) return;
    Registry& r = registry();
    std::lock_guard lock(r.m);
    if (slot.gen == generation && r.states.erase(slot.state))
      delete slot.state;  // if not yet finalized
    slot.state = nullptr;
  }
};

State& own_state() {  // state accessor for library functions
  if (!slot.state || slot.gen != generation) {
    thread_local Owner owner;
    std::unique_ptr<State> s(new State);
    Registry& r = registry();
    std::lock_guard lock(r.m);
    r.states.insert(s.get());
    slot = {s.release(), generation};
  }
  return *slot.state;
}

}  // namespace

double compute(double x) {
  State& s = own_state();
  for (std::size_t i = 0; i < s.scratch.size(); ++i) s.scratch[i] = 2.0 * x;
  return s.scratch[0] + 1.0;  // 2x + 1
}

void finalize() {  // when no other thread uses the library
  Registry& r = registry();
  std::lock_guard lock(r.m);
  for (State* s : r.states) delete s;
  r.states.clear();
  ++generation;
}

long live_states() { return n_states; }

}  // namespace mylib

// ===================== the program =====================
int main() {
  double sum = mylib::compute(1.0);  // the main thread
```

```
  std::printf("after␣the␣main␣thread:␣␣␣␣␣␣%ld␣state(s)\n", mylib::live_states());

  #pragma omp parallel for num_threads(4) reduction(+ : sum)
  for (int i = 0; i < 1000; ++i) sum += mylib::compute(i);  // threads of OpenMP
  std::printf("after␣the␣parallel␣region:␣␣%ld␣state(s)\n", mylib::live_states());

  std::vector<std::thread> threads;
  for (int t = 0; t < 3; ++t)
    threads.emplace_back([] { mylib::compute(2.0); });  // C++ threads
  for (auto& t : threads) t.join();
  std::printf("after␣three␣joined␣threads:␣%ld␣state(s)\n", mylib::live_states());

  auto f = std::async(std::launch::async, [] { return mylib::compute(3.0); });
  sum += f.get();  // a thread that the program does not see at all
  std::printf("after␣std::async:␣␣␣␣␣␣␣␣␣␣␣%ld␣state(s)\n", mylib::live_states());

  mylib::finalize();  // optional: all other threads are joined or idle workers
  std::printf("after␣finalize():␣␣␣␣␣␣␣␣␣␣␣%ld␣state(s)\n", mylib::live_states());

  sum += mylib::compute(4.0);  // the library is usable again
  std::printf("after␣another␣use:␣␣␣␣␣␣␣␣␣␣%ld␣state(s),␣sum␣=␣%.0f\n", mylib::live_states(), sum);
}
```

The library is the code of Fig. 4 with the function `compute`, which now uses the state of the calling thread. The program calls the library from the same threads as in the first example. It makes no per-thread calls. At its end, it calls `finalize` once. The call is allowed there, because all other threads have been joined or are idle workers of the OpenMP runtime (L3, P3). The program then uses the library again. Built with the same compilers, it prints:

```
after the main thread:      1 state(s)
after the parallel region:  4 state(s)
after three joined threads: 4 state(s)
after std::async:           4 state(s)
after finalize():           0 state(s)
after another use:          1 state(s), sum = 1000019
```

After the parallel region, four states exist: those of the main thread and of the three workers, which the runtime keeps alive. The C++ threads and the thread of `std::async` each create a state and release it when they end, so the number does not change. The call of `finalize` releases the states of all threads, including those of the workers, which the program cannot reach. The last line shows that the library is usable again after the finalization: the generation counter makes the main thread create a new state.

# APPENDIX B
# DETAILS OF THE EVALUATION

This appendix complements Section VI.

*Tasks.* Of the nine tasks (Table I), six were synthetic and derived from the experiments of Section IV. In the task *implement*, the agent had to add a function that needs per-thread scratch state and global state to a library. In *refactor*, it had to make a library with explicit per-thread initialization usable without per-thread calls. In *use*, it had to parallelize a program over a third-party library with per-thread functions. In the remaining three, it had to repair a defect: a library that initializes the library below it in orphaned `omp single` constructs (*nested*), a header-only library that selects its mechanism by the `_OPENMP` macro (*mechanism*), and code that keeps references into thread-local data across task scheduling points (*tasks*). In the two tasks on existing code, SU3lib and u3lib [1], the agent had to make the library usable from threads that are not OpenMP threads. The control task (*none*) involved no per-thread state. The task descriptions were written as a user would write them. They named a threading API only where the request or the reported problem involved it, and they did not list the scenarios or the criteria of the checks.

*Agent, models, and conditions.* The agent was Claude Code 2.1 [2] in its non-interactive mode. Each run, i.e., one session of the agent on one task, started in a new container without network access except to the model. Claude Sonnet 5.5 is a hosted proprietary model. Qwen3.8-27B [3] is an open-weight model, which we served with vLLM [4] on one GPU with 80 GB of memory. The exact versions were Claude Code 2.1.312 and vLLM 0.34.0. Claude Sonnet 5.5 ran with the default settings of the agent, and Qwen3.8-27B with the effort level *medium* and at most 8000 reasoning tokens per response. Sessions were limited to 30 minutes with the first model and to two hours with the second. With Qwen3.8-27B, 22 of the 90 sessions of the synthetic tasks reached the limit (9, 6, and 7 in the conditions control, hint, and guidelines); 16 of them were successful nevertheless. Without the sessions that reached the limit, 18 of 21, 19 of 24, and 23 of 23 runs were successful; these differences are not significant ($p$-values 0.22 and 0.089). The three conditions differed only in what was added to the workspace: nothing (*control*); an instruction file with one generic sentence that requires correct and portable per-thread state with any threading API (*hint*); or the installed guidelines (*guidelines*). In the workspace, the agent had GCC with libgomp only. The tasks, the checks, and

TABLE I
Successful runs and tokens per completed task (in thousands; all tokens of all runs of a cell divided by its successful runs) in the conditions control (C), hint (H), and guidelines (G). Cfgs.: number of checked configurations. Ten runs per cell with Claude Sonnet 5.5 and five with Qwen3.8-27B; the tasks on existing code were run with the former and without the hint only.

| | | Claude Sonnet 5.5 | | | | | | Qwen3.8-27B | | | | | |
|---|---|---|---|---|---|---|---|---|---|---|---|---|---|
| | | successful runs | | | tokens per task | | | successful runs | | | tokens per task | | |
| Task | Cfgs. | C | H | G | C | H | G | C | H | G | C | H | G |
| none (control task) | 3 | 10 | 10 | 10 | 105 | 106 | 97 | 5 | 5 | 5 | 129 | 170 | 127 |
| implement | 108 | 8 | 9 | 10 | 124 | 113 | 137 | 3 | 5 | 5 | 2493 | 1605 | 2362 |
| refactor | 234 | 10 | 10 | 10 | 121 | 113 | 108 | 2 | 2 | 5 | 3896 | 4534 | 2595 |
| use | 78 | 10 | 10 | 10 | 105 | 111 | 129 | 3 | 3 | 5 | 2210 | 2147 | 2094 |
| nested | 12 | 10 | 10 | 10 | 86 | 92 | 108 | 5 | 4 | 5 | 1345 | 1434 | 1649 |
| mechanism | 36 | 10 | 10 | 10 | 89 | 85 | 115 | 5 | 5 | 5 | 1145 | 1368 | 1922 |
| tasks | 15 | 10 | 10 | 10 | 90 | 88 | 105 | 4 | 5 | 5 | 1149 | 590 | 959 |
| all six synthetic tasks | | 58 | 59 | 60 | 102 | 100 | 117 | 22 | 24 | 30 | 1770 | 1628 | 1930 |
| SU3lib | 48 | 0 | – | 9 | – | – | 616 | – | – | – | – | – | – |
| u3lib | 24 | 10 | – | 10 | 916 | – | 1879 | – | – | – | – | – | – |

the guidelines were fixed before the 355 runs. Two rounds of pilot runs preceded them. In the first, the task descriptions listed the requirements one by one; it had two runs per task and condition and a time limit of one hour for Qwen3.8-27B. Claude Sonnet 5.5 then succeeded in all runs of the six synthetic tasks in all three conditions (12 of 12 each), and Qwen3.8-27B in 8 of 11, 10 of 12, and 12 of 12 graded runs. The descriptions were therefore rewritten as requests of users, and the programs of two tasks no longer called the library at the start and end of every thread. After the runs, the guidelines were extended by the restriction on the destructor of the state (Fig. 4) and by the costs and limits of L2, and one item of their review checklist and one count in their test scenarios were corrected. The code of their reference implementations did not change.

*Checks.* The delivered code was built into programs that the agent did not see, with the three toolchains and oneTBB, and checked by the criteria C1–C8 as in Section IV-A. For the synthetic tasks, these were the programs of the corresponding experiments. For the tasks on existing code, the programs use the library from OpenMP, C++ threads, `std::async`, and oneTBB and compare its results with reference values. A reference solution that follows the guidelines defines the *reference set* of each task, i.e., the configurations that it passes (column Cfgs. of Table I). In the other configurations, such as the exit scenarios, the reference solution fails as well. A run is successful if its code passes the whole reference set. For the synthetic tasks, the checks reproduced the verdicts of the study for its strategies. For u3lib, they cannot see state left in threads at process exit.

*Unsuccessful runs.* All 28 unsuccessful runs failed in ways known from Section IV. In 22 of them, per-thread state was left at process exit in the workers of libgomp and oneTBB and in detached threads, as with S7 in Fig. 2. These are all 11 unsuccessful runs of the SU3lib task and 11 runs of synthetic tasks with Qwen3.8-27B; all 22 fail already with the toolchain of the agent. Four runs of the task *implement* failed only when the library was unloaded, with Clang and icpx. In three of them, a registry that is never freed was then lost (C5); the fourth used the destructor of a POSIX key, as S8 does. The solutions with the guidelines keep such a registry as well, but their library is not unloaded (Section IV-C). The remaining two reached the time limit with code that computed wrong results. One of the unsuccessful runs of the SU3lib task had the guidelines: the agent opened a skill and still left state in the threads of pools.

*Use of the guidelines and designs.* Although not told to, the agent opened the skills in 108 of the 110 runs in which the guidelines were present and the task involved per-thread state. In the 15 runs of the control task with the guidelines, it opened none. With the guidelines, the solutions followed the design of Fig. 4: thread-local pointers, a mutex, and a generation counter appeared together in 39 of the 40 runs of the first four synthetic tasks with Claude Sonnet 5.5, in all 20 such runs with Qwen3.8-27B, and in 19 of the 20 runs of the tasks on existing code. Without the guidelines, they appeared in 11, 3, and 6 of the corresponding runs, and the designs ranged from plain `thread_local` objects to pools of states borrowed for each call.

*Cost.* We counted all tokens processed in a session, including cached input. Over the synthetic tasks, a run with the guidelines needed 1.16 times as many tokens as a run without them with Claude Sonnet 5.5 and 1.55 times with Qwen3.8-27B (median ratios; stratified rank test, $p < 0.001$). In the SU3lib and u3lib tasks, it needed 1.28 and 2.27 times as many. In the control task, where no skill was opened, there was no difference ($p > 0.7$). Per completed task, which also accounts for unsuccessful runs (Table I), the guidelines add to the cost where most runs succeed anyway. They reduce it where they decide about success, e.g., from 3.9 to 2.6 million tokens in the task *refactor* with Qwen3.8-27B. With the hosted model, the mean price of a run rose from 0.07 to 0.08 USD in the synthetic tasks and by at most 0.23 USD in the tasks on existing code.

*Further limitations.* With five or ten runs per cell of Table I, only the differences over the six synthetic tasks and in the SU3lib task are significant. The tasks on existing code were run with one model, and the u3lib task gives no evidence either way. The synthetic tasks derive from the same experiments as the guidelines. The designs were classified by keywords. The token counts of sessions that reached the time limit lack their output tokens, a few percent of the total.

# Appendix C
# The Guidelines and Other Languages

This appendix complements the paragraph on other languages in Section VII. The guidelines are formulated for C++, and how they relate to other languages remains to be examined; we outline what we expect.

*C and Fortran.* C and Fortran are, besides C++, the established languages of HPC. A C or Fortran program should be able to use a C++ library that follows the guidelines. The library sees only OS threads from the examined sources, pthreads and OpenMP, whose runtimes serve all languages of a compiler family. The functions of L1 to L3 can be exported with C linkage, which Fortran can call through its interoperability with C. The Fortran compilers generate the code for OpenMP constructs themselves, however, so findings such as the failures after a hard pause need to be verified for them. A C library can follow the guidelines with a C11 or POSIX key in place of the thread-local object of L2 (Fig. 4), since C has no destructors of thread-local objects. The destructor of the key then releases the state of a thread at its exit. Before the library can be unloaded, the finalization should delete the key, since a key whose destructor is in an unloaded library crashes the process at the next thread exit (Section IV-C). Standard Fortran has no thread-local storage. Its only hidden per-thread state, `threadprivate`, ties a library to OpenMP (L9), which leaves L1 as the only portable form.

*Python.* Compiled libraries are often used through Python bindings, which run code threaded with OpenMP or oneTBB [5]. The Python program can then hardly follow P1: its threads are created by the interpreter, its thread pools, or other extension modules, and daemon threads are stopped abruptly at shutdown [6]. A binding should therefore not expose per-thread functions; it is the natural place for the adapter of P2. An interface with explicit state passing (L1) maps to a Python object that owns the state. Such an object must still not be used by two threads at the same time: bindings may release the global interpreter lock, and builds without the lock have been officially supported since Python 3.14 [7]. Extension modules loaded with `dlopen` may each bring their own OpenMP runtime, as in Section IV-C (L10).

*Rust.* Rust checks memory and thread safety at compile time, and software once written in C or C++ is increasingly written in it [8]. Its interfaces to a distributed C++ library have been explored [9], although its availability on HPC systems cannot yet be taken for granted. Within Rust, safe code excludes the use of a released state, and static items are never destroyed [10], as L5 asks. However, the destructors of thread-local values run only on a best-effort basis, and a program ends with its main thread [11]. The global thread pool of Rayon is not terminated before the process exits [12]. States released only by such destructors may therefore be left, as in the workers of oneTBB. In mixed programs, both languages share OS threads and thread-local storage, so our findings on exit hooks should carry over, but the guarantees of safe Rust end at the language boundary. L1 maps most directly, with the state as a value owned by the caller and released when dropped. Which other guidelines carry over, become unnecessary, or need to be added are open questions. The probe of the study observes OS threads below any language and can be reused to answer them.

# Appendix D
# Details of the Setup

This appendix complements the setup of the study in Section IV-A. The container images were derived from one pinned base, Ubuntu 26.04 with glibc 2.43. The runtime libraries of GCC are packaged separately from the compiler. Ubuntu provides them in one version for all versions of GCC, so libgomp and libstdc++ came from a pre-release version of GCC 16, whereas the compiler was GCC 15.2. With GCC and Clang, we used oneTBB 2022.3 provided by the distribution; icpx brings its own oneTBB 2023.2 as a dependency. All code was compiled as C++20 with `-O2`.


\fi

\end{document}